\pdfoutput=1
\documentclass{article} % For LaTeX2e
\usepackage{colm2024_conference}

\makeatletter
\fancyhfoffset[L]{0pt}
\fancyhfoffset[R]{0pt}
\makeatother

\usepackage{microtype,multirow}
\usepackage{booktabs,enumitem,array,tabularx}
\usepackage{url}
\usepackage{amsmath,amssymb}
\usepackage{caption}
\usepackage{float}
\usepackage{placeins}
\usepackage{xcolor} % needed for \definecolor
\usepackage{graphicx}
\usepackage{tikz}
\makeatletter\DeclareTextCommand{\textunderscore}{OT1}{{\fontencoding{T1}\selectfont\char95}}\makeatother
\usepackage{hyperref} % provides \href; load late
\usepackage{fancyhdr}
\usepackage{setspace}
\makeatletter
\providecommand{\github}{}
\providecommand{\huggingface}{}
\providecommand{\modelscope}{}
\providecommand{\ghlink}{}
\providecommand{\hflink}{}
\providecommand{\mslink}{}
\makeatother

\providecommand{\dtok}[1]{\texttt{\detokenize{#1}}}

\newcommand{\rtmini}{\mbox{Realtime1-Mini}}
\newcommand{\rtthinker}{\mbox{Realtime1-Mini-Thinker}}

\newcommand{\firstpagelogobox}{\includegraphics[height=5mm]{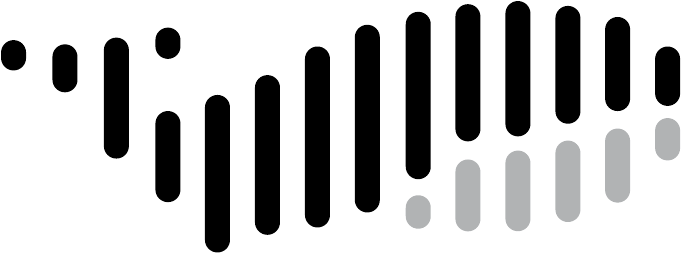}}
\definecolor{darkblue}{rgb}{0, 0, 0.5}
\hypersetup{colorlinks=true, citecolor=darkblue, linkcolor=darkblue, urlcolor=darkblue}

\title{Fish Audio Realtime1-Mini Technical Report}
\date{} % hide date (and its vertical space)

\author{\centering Fish Audio Team}
\makeatletter
\def\@author{\vspace{-0.4em}\centering Fish Audio Team\vspace{-0.8em}}
\makeatother

\begin{document}

% Remove COLM submission/camera-ready header lines.
\pagestyle{fancy}
\fancyhf{}% clear header/footer
\fancyhead{}% keep header empty (keep the decorative rule)
\renewcommand{\headrulewidth}{0.8pt}
\renewcommand{\footrulewidth}{0.8pt}
\fancyhfoffset[L]{8pt}
\fancyhfoffset[R]{0pt}
\fancyfoot[L]{}
\fancyfoot[C]{\footnotesize \strut\thepage}
\renewcommand{\footrulewidth}{0pt}

% First page: reserve a top-left header area for the Fish Audio logo and wordmark.
\setlength{\headheight}{30pt}
\fancypagestyle{firstpage}{%
  \fancyhf{}
  \fancyhead[L]{\raisebox{8pt}{\firstpagelogobox\hspace{6pt}\raisebox{2.8pt}{\includegraphics[height=3mm]{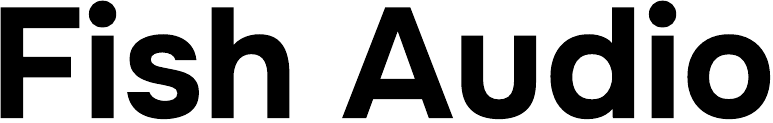}}}}
  \renewcommand{\headrulewidth}{0.6pt}
  \renewcommand{\footrulewidth}{0.6pt}
  \setlength{\headwidth}{\textwidth}
  \fancyhfoffset[L]{0pt}
  \fancyhfoffset[R]{0pt}
  \fancyfoot[L]{\footnotesize \strut\copyright\ 2026 39 AI, Inc All rights reserved.}
  \fancyfoot[C]{}
}
\setlength{\footskip}{24pt}

\vspace*{-0.3cm}
\maketitle
\thispagestyle{firstpage}
\fancyhead[L]{}
\fancyhead[C]{}
\fancyhead[R]{}
\mbox{}
\vspace{-40pt}
\begin{center}
  {\small
    \href{https://github.com/fishaudio/fish-realtime}{\raisebox{-0.2ex}{\includegraphics[height=1.7ex]{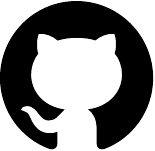}}}\quad\url{https://github.com/fishaudio/fish-realtime}\par
    \href{https://huggingface.co/collections/fishaudio/fish-audio-realtime1-mini}{\raisebox{-0.2ex}{\includegraphics[height=1.7ex]{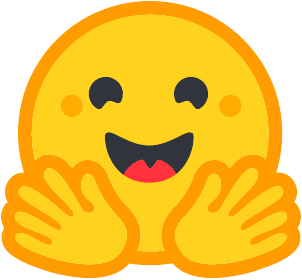}}}\quad\url{https://huggingface.co/collections/fishaudio/fish-audio-realtime1-mini}\par
    {\raisebox{-0.2ex}{\includegraphics[height=1.7ex]{logos/logo}}}\quad\url{https://fish.audio}\par
  }
\end{center}

\let\oldabstract\abstract
\let\endoldabstract\endabstract
\renewenvironment{abstract}{
  \begin{center}
    \begin{minipage}{0.88\textwidth}
    \begin{oldabstract}}{
      \end{oldabstract}
    \end{minipage}
\end{center}}

\begin{abstract}
  \vspace{10pt}

  We present Fish~Audio~\rtmini{}, the speech-in, text-out reasoning model behind Fish~Audio's full-duplex real-time voice agent.
  It pairs a causal streaming audio encoder with \rtthinker{}, a 35B-A3B hybrid linear-attention mixture-of-experts language model that reasons in an explicit thinking block before it replies or calls a tool.
  We convert a pre-trained non-causal audio encoder into a causal one, so that audio can be encoded as it arrives and never has to be encoded again, then align it to the frozen \rtthinker{} and keep it frozen for the rest of training.
  \rtthinker{} is then trained with audio-text mid-training, supervised fine-tuning for reasoning and voice-agent behavior, and three stages of reinforcement learning, the last on simulated noisy phone calls with interrupting callers, where one outcome reward trains how the model uses what it hears together with how it thinks and acts; during this stage its thinking per turn became about a fifth shorter.
  With a language model that activates 3B of its 35B parameters per token, our voice agent reaches an index of \textbf{84.9} on the Artificial~Analysis Speech-to-Speech leaderboard, fifth among 23 systems; among the flagship real-time systems of major labs that we compare against, it is third on the index and first on Big~Bench~Audio (\textbf{99.7}) and $\tau$-Voice~2.0 (\textbf{80.7}).
  On Audio~MultiChallenge, evaluated on the standalone Thinker model (offline text-output, not the full-duplex voice agent) using the open-source release, \rtmini{} passes \textbf{63.6\%} of the multi-turn spoken dialogues; only Gemini~4 models score higher on the official text-output leaderboard.
  We open-source \rtmini{}, and readers can try our real-time voice agents at \textbf{\url{https://fish.audio}}.

\end{abstract}

\begin{figure}[!htb]
  \centering
  \includegraphics[width=\linewidth]{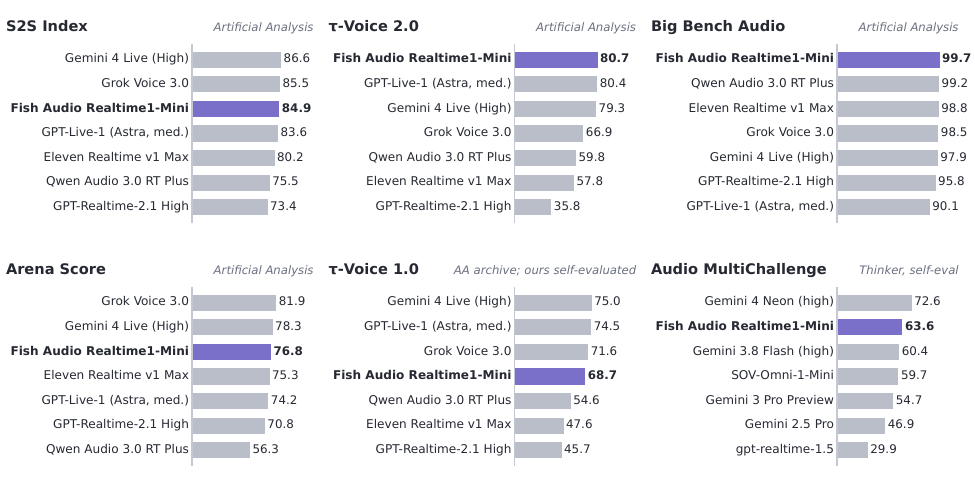}
  \caption{\textbf{Main results of Fish~Audio~\rtmini{} (purple) and other systems (gray), each panel sorted by score.}
    The first four panels are Artificial~Analysis Speech-to-Speech v2.1 results for flagship real-time voice systems from major labs, each tested by Artificial~Analysis through its public endpoint: other systems' scores are from the leaderboard on December~11, 2026, and ours are Artificial~Analysis's official results for our production endpoint.
    The S2S index averages Big~Bench~Audio, $\tau$-Voice~2.0, the Arena score, and the Arena task success rate (Table~\ref{table:aa-s2s}).
    For $\tau$-Voice~1.0, which Artificial~Analysis has retired, other systems' scores are from its archived board, and ours is the mean of our own three runs of its protocol on our production endpoint.
    The last panel shows the average pass rate on Audio~MultiChallenge: other models are from the official text-output leaderboard, judged with o4-mini; ours evaluates the standalone Thinker model (text-output, not the full-duplex voice agent) on the open-source release, judged with GPT-5~Mini.
    Details are in Section~\ref{sec:evaluation}.}
  \label{fig:teaser}
\end{figure}

\section{Introduction}\label{sec:intro}
\widowpenalty=10000 \clubpenalty=10000 \makeatletter\@clubpenalty=10000 \makeatother

Voice agents now handle multi-turn work such as customer support and bookings, where they must listen continuously, catch names and account numbers over noisy phone lines, follow a policy across many tool calls, and respond at once when the caller cuts in~\citep{defossez2024moshi,lu2026fullduplexsurvey}.
Some systems reason as the caller speaks~\citep{wu2026chronological} or call tools while generating speech~\citep{huang2025stepaudio,zhang2026duplexsla}.
Cascading a speech recognizer into a text model loses whatever the transcript misses, and a single misheard digit can derail the rest of a call.
Audio language models avoid the transcript, but most of them use audio encoders that look at future frames, across the whole utterance or within chunks of several seconds~\citep{xu2025qwen3omni,wu2025stepaudio2}, so they must wait for the audio to end or encode it again as more arrives.

We present Fish~Audio~\rtmini{}, the reasoning model behind Fish~Audio's full-duplex voice agent.
It hears the caller directly through a causal streaming audio encoder, thinks in an explicit reasoning block, and then replies in speakable text or calls a tool; a streaming turn detector~\citep{fishaudio2026atd} decides when to respond, and Fish~Audio's text-to-speech engine speaks the reply.
Its language model, \rtthinker{}, is a 35B-A3B hybrid linear-attention mixture of experts.
We made a pre-trained audio encoder causal, aligned it to the frozen \rtthinker{}, and kept it frozen for the rest of training (Section~\ref{sec:model}).
\rtthinker{} then went through audio-text mid-training, two stages of supervised fine-tuning, and three stages of reinforcement learning without a KL penalty, the last on simulated noisy phone calls with callers who interrupt (Section~\ref{sec:training}).
Because the evidence of the caller's audio sits in the model's context, that last stage trains how the model uses it, together with how it reasons and acts, with one outcome reward; in a usual cascade the reward reaches only the language model that reads the transcript, and the recognizer's decisions stay outside the policy unless the recognizer is trained with reinforcement learning too.

Figure~\ref{fig:teaser} summarizes the main results of Section~\ref{sec:evaluation}.
On the Artificial~Analysis Speech-to-Speech leaderboard~\citep{artificialanalysis2026s2s}, our voice agent scores 84.9, fifth among 23 systems and third among the flagship systems of major labs that we compare against, behind Gemini~4~Live~(High) (86.6) and Grok~Voice~3.0 (85.5), with a language model that activates 3B of its 35B parameters per token.
It is the best of those systems on Big~Bench~Audio (99.7) and $\tau$-Voice~2.0 (80.7), but the weakest on the Arena task success rate (82.6, against 86.6--94.8), which measures tool-call success in live conversations.
On Audio~MultiChallenge, evaluated on the standalone Thinker model (text-output, not the full-duplex voice agent) using the open-source release, it passes 63.6\% of the multi-turn spoken dialogues; only Gemini~4 models score higher on the official text-output leaderboard.

\section{Model}\label{sec:model}
\thispagestyle{fancy}

\subsection{Architecture}\label{sec:architecture}

\begin{figure}[t]
  \centering
  \includegraphics[width=\linewidth]{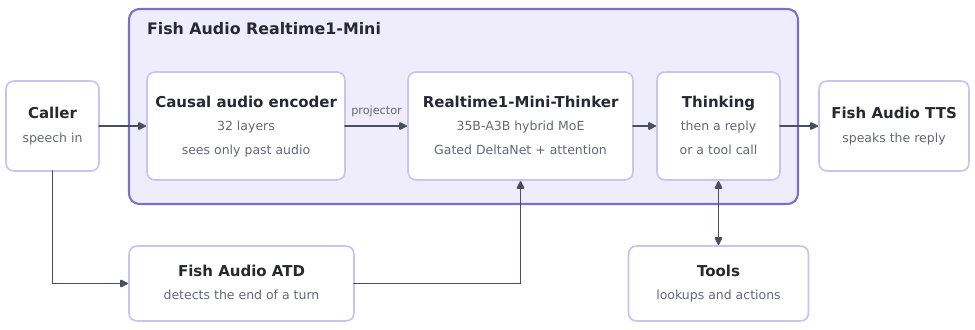}
  \caption{\textbf{Fish~Audio~\rtmini{} in the voice agent.}
    Fish~Audio~ATD detects the end of the caller's turn; inside \rtmini{}, a causal encoder encodes the caller's audio and \rtthinker{} thinks and then replies or calls a tool; Fish~Audio~TTS speaks the reply.}
  \label{fig:arch}
\end{figure}

\rtmini{} is the brain of a three-part full-duplex voice agent (Figure~\ref{fig:arch}).
Fish~Audio~ATD~\citep{fishaudio2026atd} listens to the caller and decides every 320\,ms whether the caller's turn has ended, including after the caller interrupts the agent.
\rtmini{} then reads the caller's audio, thinks, and either replies or calls a tool, and Fish~Audio's text-to-speech engine speaks the reply as it streams out, decoupling reasoning from speech synthesis~\citep{zhang2024wavelet,yan2025stepaudioeditx}.
The agent is served through an OpenAI~Realtime-compatible WebSocket API, the endpoint that the live benchmarks in Section~\ref{sec:eval-live} test.

Table~\ref{table:arch} lists the configuration.
Audio at 16\,kHz is turned into 128-bin log-mel frames with a 25\,ms window and a 10\,ms hop, computed without centering so that no frame depends on later samples.
A stem of three stride-2 convolutions turns each 1-second block of 100 frames into 13 tokens, so a minute of speech becomes about 780 audio tokens.
A 32-layer Transformer encodes them, each token attending only to itself and the previous 255 tokens (Section~\ref{sec:encoder}), and a two-layer projector maps the continuous encoder output---without discrete audio tokenization~\citep{zhang2025framerates,zhang2026wertrap,zhang2026tokenizerfusion}---into the embedding space of \rtthinker{}, where the audio tokens sit inline with text.
\rtthinker{}, initialized from Qwen3.5-35B-A3B~\citep{qwen2026qwen35}, has 35B total and 3B active parameters per token.
It repeats a block of three Gated~DeltaNet linear-attention layers~\citep{yang2025gated} and one gated full-attention layer~\citep{qiu2025gated} ten times, and every layer is a mixture of experts~\citep{shazeer2017outrageously} with 256 routed experts, 8 of them active per token, plus a shared expert.
Only the ten attention layers keep a key-value cache that grows with the conversation; each Gated~DeltaNet layer carries a state of fixed size, so a long call grows the cache in only a quarter of the layers, as in linear-time speech backbones~\citep{zhang2025mambaspeech,zhang2025rethinkingmamba}.
A single multi-token prediction (MTP) layer~\citep{gloeckle2024better,lin2026paraasr} trains with \rtthinker{} and drafts tokens for speculative decoding.

\begin{table}[htbp]
  \centering
  \caption{\textbf{Configuration of Fish~Audio~\rtmini{}.}}
  \label{table:arch}
  \small
  \setlength{\tabcolsep}{6pt}
  \renewcommand{\arraystretch}{1.1}
  \begin{tabularx}{\textwidth}{@{} >{\raggedright\arraybackslash}p{3.9cm} >{\raggedright\arraybackslash}X @{}}
    \toprule
    \textbf{Component} & \textbf{Configuration} \\
    \midrule
    Audio features & 16\,kHz input; 128-bin log-mel; 25\,ms window, 10\,ms hop; not centered \\
    Convolutional stem & Three stride-2 2D convolutions (width 480) on each 1\,s block; 13 tokens per second \\
    Audio encoder & 32 layers, width 1,280, 20 heads, FFN 5,120, GELU; RoPE (base 10,000); attends to the previous 255 tokens and no later token \\
    Projector & Two layers, 1,280 $\rightarrow$ 2,048 \\
    \rtthinker{} & 35B-A3B language model; 40 layers, width 2,048; vocabulary 252,288; context 262,144 tokens \\
    Layer pattern & $10\times$[3 Gated~DeltaNet layers (16 key and 32 value heads, dim 128) + 1 gated attention layer (16 query and 2 KV heads, dim 256)] \\
    Attention details & Gated attention: output gate, QK normalization, rotary embedding on a quarter of each head (base $10^{7}$). Gated~DeltaNet: short convolution of width 4 \\
    Experts & 256 routed experts (top-8, FFN 512) and 1 gated shared expert (FFN 512) in every layer \\
    Speculative decoding & One MTP layer drafting three tokens \\
    \bottomrule
  \end{tabularx}
\end{table}

\paragraph{Conversation format.}
\rtmini{} handles a call as one multi-turn conversation.
The system prompt holds the agent's instructions and its tool definitions; each caller turn enters only as audio tokens, with no transcript, and tool results enter as text.
Each assistant turn opens with a thinking block (\dtok{<think>} \dots\ \dtok{</think>}) and then gives either a reply, which is spoken to the caller, or a tool call.
Earlier assistant turns keep only their replies and tool calls, so the context grows with what was said and done in the call, not with past reasoning.

\paragraph{Serving.}
We serve the model on a custom engine built on SGLang~\citep{zheng2024sglang}.
Each call stays in the engine as a session that holds its attention cache and Gated~DeltaNet states, so a new caller turn or tool result is prefilled on top of the stored conversation, and the earlier part of the call is not processed again.
Because the encoder is causal, the engine can also encode and prefill the caller's audio while the caller is still speaking.
On one B200 GPU, measured with an earlier checkpoint of the same architecture, sessions lower the time to first token from 250--300\,ms to 77--85\,ms, and speculative decoding with the MTP layer drafting three tokens raises decoding speed from 243 to 367 tokens per second, with outputs that differ from standard decoding only through floating-point reduction order.

\subsection{Causal Audio Encoder}\label{sec:encoder}

Our audio encoder descends from the encoder of Qwen3-Omni-30B-A3B-Captioner~\citep{xu2025qwen3omni}.
That encoder is not causal: its mel frames are centered, so each frame reads 12.5\,ms of later audio; its absolute positions restart in every attention segment; and it attends in both directions within segments of about 8 seconds.
In a live call, it would have to wait for each segment to end, or encode the segment again as more audio arrives.

We first made it causal in an earlier 2B audio language model, retraining the encoder under several low-latency designs: causal attention on centered frames, with or without one token of lookahead in the first layer; non-centered frames with rotary positions; and non-centered frames with rotary positions and a past-only sliding window.
We kept the last design.
It computes mel frames without centering, uses RoPE~\citep{su2021roformer} over the whole audio sample with up to 32,000 positions, and lets each token attend to itself and the previous 255 tokens, about 20 seconds of audio, but to no later token.
The convolutional stem is unchanged and still downsamples each 1-second block on its own, so a token reads at most 70\,ms ahead within its block and nothing beyond it.
Each block can therefore be encoded once, as soon as its audio is complete, and its tokens never change afterwards.
This design is less accurate than the original bidirectional encoder, as expected under a tighter latency budget, but it was the most accurate and the cheapest of the low-latency designs.

We then aligned the causal encoder to \rtthinker{} in two stages, with \rtthinker{} frozen (Figure~\ref{fig:training}).
Both stages predict text from audio input, so the encoder and the projector must learn to produce inputs that the unchanged \rtthinker{} can already read.
The first stage trains only the projector, for 6,800 steps at a learning rate of $10^{-3}$, to connect the encoder to \rtthinker{}.
The second trains the encoder together with the projector, for 20,400 steps at $10^{-4}$, so that the encoder, made causal inside a 2B model, adapts to the much larger \rtthinker{}.
\rtthinker{} is bitwise unchanged after both stages and first learns from audio in mid-training.
From then on, the encoder body stays frozen: in the final model, 521 of the 525 tensors of the encoder module are bitwise identical to the end of alignment, and the four that changed belong to the projector.

\section{Training}\label{sec:training}

\begin{figure}[t]
  \centering
  \includegraphics[width=\linewidth]{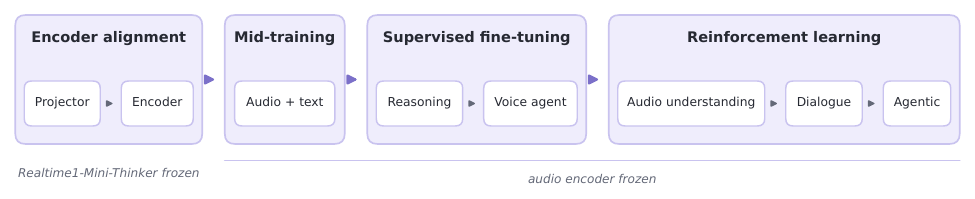}
  \caption{\textbf{Training steps of Fish~Audio~\rtmini{}.}
    \rtthinker{} stays frozen while the causal encoder is aligned to it, and the audio encoder stays frozen in every later step.}
  \label{fig:training}
\end{figure}

After alignment, we train \rtthinker{} in three phases: mid-training, supervised fine-tuning (SFT), and reinforcement learning (RL) (Figure~\ref{fig:training}); the projector is trained along with it except in the audio understanding and agentic RL stages.
The encoder stays frozen in all of them, so every phase adapts \rtthinker{} to the same audio representation.
Appendix~\ref{app:training} gives the hyperparameters of every step.

\paragraph{Common setup.}
Audio is only ever an input: every loss is computed on text tokens.
The supervised phases pack examples into sequences of 32K tokens, average the loss over the supervised tokens of each sequence and then over the sequences of a step, and use the Muon optimizer~\citep{jordan2024muon} with BF16 compute and FP32 master weights.
The MTP layer is trained together with \rtthinker{} in these phases and kept fixed in RL, which uses Adam.

\paragraph{Thinking format.}
Training follows the conversation format of Section~\ref{sec:architecture}.
Audio models can learn to reason from textual traces~\citep{tian2025stepaudior1} or audio-conditioned latent targets~\citep{wu2026jelar}.
For examples that need reasoning, we supervise both the thinking block and the reply in text.
Examples that do not, such as transcription, start with an empty thinking block whose tokens carry no loss, so the model learns these tasks without learning to stop thinking whenever it hears audio.
In multi-turn examples only the current assistant turn has a thinking block, as at inference.

\subsection{Mid-Training}\label{sec:midtrain}

Mid-training is where \rtthinker{} first learns from audio.
Starting from the aligned model, it updates all of \rtthinker{}, the projector, and the MTP layer for about 97K steps of 128 sequences each, with a cosine learning-rate schedule from a peak of $2{\times}10^{-5}$ and an MTP loss weight of 0.1.
Text and audio are mixed throughout, so that \rtthinker{} learns to understand audio while keeping its text and reasoning ability.

\subsection{Supervised Fine-Tuning}\label{sec:sft}

SFT has two steps, each starting from the previous checkpoint and training on 64 sequences per step.

The first (1.8K steps, peak learning rate $2{\times}10^{-5}$) re-anchors the thinking format on audio input.
After mid-training, the model sometimes ended its turn inside the thinking block when answering about audio, leaving no visible answer.
This step gives audio prompts the same behavior as text prompts: think, close the thinking block, and then answer.

The second (0.8K steps, peak learning rate $10^{-5}$) teaches the behavior of a voice agent on a phone line.
The caller's turns arrive as audio, and the agent carries out multi-turn tasks with tools, thinking before every reply and tool call.
It learns to catch names, numbers, and other identifiers and confirm them with the caller, to recover when the caller corrects it, and, after an interruption, to reply briefly and lead with a single question.

\subsection{Reinforcement Learning}\label{sec:rl}

Like recent audio-language models~\citep{wu2025stepaudio2,lin2026stepaudio25}, our RL has three stages: audio understanding, dialogue, and agentic.
All three use GRPO~\citep{shao2024deepseekmath} with 8 samples per prompt, Adam at a constant learning rate of $10^{-6}$, and no KL penalty.
In the dialogue and agentic stages, samples are drawn at temperature 1.0 with thinking enabled, and each batch is used for one update; the advantage of a sample is its reward minus the mean reward of its group, without division by the group's standard deviation, and the clipped policy loss (clip ratio 0.2) is averaged over tokens.

\paragraph{Audio understanding RL.}
The first stage strengthens reasoning about audio.
Each prompt pairs audio with a question that has a reference answer, and the reward checks the final answer against it, with rules and an LLM judge.
Only \rtthinker{} is trained: the projector is frozen along with the encoder.
Each batch samples 8 replies to each of 32 prompts, each reply with up to 8,192 tokens of thinking and answer.

\paragraph{Dialogue RL.}
To improve the user's interactive experience in multi-turn spoken dialogue~\citep{deng2025multibench,zhang2026stepaudior15}, the second stage applies rubric-based reinforcement learning.
Given the preceding turns of a conversation with the user's turns as audio, the model generates the next reply, which is evaluated against a conversation-specific rubric using an LLM judge and programmatic checks where applicable.
By grading replies on explicit criteria covering conversational quality and user intent---and assigning zero reward to empty replies or unclosed thinking blocks---this stage trains both \rtthinker{} and the projector to produce more natural, reliable multi-turn responses.

\paragraph{Agentic RL.}
The last stage trains the full agent loop in simulated multi-turn voice calls.
Each task specifies a goal, domain rules, and tools backed by a stateful environment, while an LLM-simulated user holds private information to share as the conversation unfolds; user utterances are synthesized with background noise and telephony channel effects, and the model receives only the audio.
Each group contains 8 calls of the same task under matched user settings.
Across groups, we mix standard turn-taking with more realistic full-duplex conditions in which the user may speak concisely, deliver longer utterances in incremental segments, or interrupt mid-reply---truncating interrupted agent turns in the dialogue history to what the user actually heard---under a per-call time limit.

Each call receives one outcome reward $R$, and each model turn in the call is a training sample with its own advantage $A$:
\begin{equation}
  R = s - 0.3\,m, \qquad A = (R - \bar{R}) - \alpha\,c - 0.5\,\mathbb{I}[\text{style}],
  \label{eq:rl}
\end{equation}
where $s \in \{0, 1\}$ is task success and $\bar{R}$ is the mean of $R$ over the group.
A spoken-style check flags text that a speech engine cannot read out naturally, such as lists, symbols, or links; $m$ is the fraction of the call's spoken replies that it flags, and $\mathbb{I}[\text{style}]$ is 1 if it flags the current turn.
Since $0.3 < 1$, every successful call still earns more than every failed one, and the per-turn term penalizes a style error where it was made, whatever the outcome of the call.
The thinking cost
\begin{equation*}
  c = \min\bigl(2,\ [\max(0, t - B) + \max(0, t - 2500)] / 2500\bigr)
\end{equation*}
charges the $t$ thinking tokens of a turn beyond a free budget $B$, counting tokens beyond 2,500 twice.
The budget is set per turn because a turn's thinking delays what the caller hears next~\citep{wu2025mindpaced}: $B$ is 512 tokens for replies and read-only tool calls and 1,024 for write actions and handoffs, which cannot be undone.
The weight $\alpha$ ramps up from 0 to 0.6 early in this stage, and the cost applies to failed calls as well as successful ones.
No other behavior is rewarded: the style and thinking terms encode product constraints, and how a task is carried out is judged only by its outcome.
The turns of a call share its prefix, so we train them as a prefix tree in which each shared prefix is computed once.

\paragraph{One reward for using the audio, thinking, and acting.}
In agentic RL, as in the first RL stage, only \rtthinker{} is trained; the encoder and the projector stay frozen.
But the audio they encode sits in the context of \rtthinker{}, so the outcome reward trains how the model uses what it hears together with how long it thinks and what it does.
In a usual cascade the same reward would reach only the language model that reads the transcript: the transcript is a discrete decision that passes no gradient back, so the recognizer's choices stay outside the policy unless it is itself trained with reinforcement learning, and the reader's reward also depends on recognition errors it cannot see.
The thinking cost $c$ is the only term of the reward that targets length, and it charges only the tokens beyond each turn's budget.
After agentic RL, on 352 held-out calls of the training environment, the mean thinking of a model turn was 21\% shorter (179 to 142 tokens) and the share of turns thinking for more than 512 tokens, the budget for replies and read-only calls, fell from 7.1\% to 3.7\% (Table~\ref{table:rl-thinking}); the task success rate on the same calls was also higher.
Most turns were within budget before this stage and the median also fell, from 97 to 85 tokens, so the change is not confined to the turns the cost charges; we did not run the stage without the cost.
Over a whole call, thinking fell by 17\%, from 4,090 to 3,379 tokens, since calls had about 4\% more turns.

\begin{table}[htbp]
  \centering
  \caption{\textbf{Thinking before and after agentic RL}, on 352 held-out simulated calls of the training environment, one run each. A turn is one decision of the model: a reply or a tool call.}
  \label{table:rl-thinking}
  \small
  \setlength{\tabcolsep}{8pt}
  \begin{tabular}{@{}lrrr@{}}
    \toprule
    & Before agentic RL & \rtmini{} & Change \\
    \midrule
    Thinking tokens per turn, mean & 179 & 142 & $-21\%$ \\
    \quad median & 97 & 85 & $-12\%$ \\
    \quad 90th percentile & 412 & 325 & $-21\%$ \\
    Turns thinking beyond 512 tokens & 7.1\% & 3.7\% & about half \\
    Thinking tokens per call & 4,090 & 3,379 & $-17\%$ \\
    Thinking share of output tokens & 79\% & 75\% & \\
    \bottomrule
  \end{tabular}
\end{table}

\section{Evaluation}\label{sec:evaluation}

% Table float placement parameters.
\renewcommand{\topfraction}{0.9}\renewcommand{\bottomfraction}{0.7}\renewcommand{\textfraction}{0.07}\renewcommand{\floatpagefraction}{0.85}
\setcounter{topnumber}{3}\setcounter{bottomnumber}{2}\setcounter{totalnumber}{4}

We evaluate the final checkpoint.
For benchmarks run several times we report the mean with a 95\% confidence interval from 10,000 bootstrap resamples of items, averaging each item over runs first~\citep{efron1979bootstrap}; Appendix~\ref{app:protocols} gives the protocols.

\subsection{Live Voice-Agent Benchmarks}\label{sec:eval-live}

Artificial~Analysis tests voice agents end to end through their public endpoints~\citep{artificialanalysis2026s2s}; for ours, that is the full system of Section~\ref{sec:architecture}.
Its Speech-to-Speech index v2.1 is the plain mean of four scores: Big~Bench~Audio (spoken reasoning questions answered in speech), $\tau$-Voice~2.0 (customer-service calls with tools in three domains), the Arena score (blind human preference between two agents), and the Arena task success rate (whether the final tool calls complete the task).
Table~\ref{table:aa-s2s} compares our agent with flagship real-time systems from major labs.

\begin{table}[htbp]
  \centering
  \caption{\textbf{Artificial~Analysis Speech-to-Speech v2.1.} Other systems' scores are from the leaderboard on December~11, 2026; ours are Artificial~Analysis's official results for our production endpoint. $\tau$-Voice~2.0 is broken down into airline, retail, and telecom. $^{\dagger}$Our own three runs of the retired $\tau$-Voice~1.0 protocol; other systems' $\tau$-Voice~1.0 scores are from Artificial~Analysis's archived board. \textbf{Bold}: best per column.}
  \label{table:aa-s2s}
  \small
  \setlength{\tabcolsep}{4pt}
  \renewcommand{\arraystretch}{1.12}
  \resizebox{\textwidth}{!}{%
  \begin{tabular}{@{}lccccccc@{}}
    \toprule
    \textbf{Model} & \textbf{S2S Index} $\uparrow$ & \textbf{BBA} $\uparrow$ & \textbf{$\tau$-Voice 2.0} $\uparrow$ & \textbf{Air / Ret / Tel} & \textbf{Arena} $\uparrow$ & \textbf{Task Succ.} $\uparrow$ & \textbf{$\tau$-Voice 1.0} $\uparrow$ \\
    \midrule
    Gemini 4 Live (High) & \textbf{86.6} & 97.9 & 79.3 & 80.7 / \textbf{72.7} / 84.7 & 78.3 & 90.7 & \textbf{75.0} \\
    Grok Voice 3.0 & 85.5 & 98.5 & 66.9 & 71.3 / 54.0 / 75.3 & \textbf{81.9} & \textbf{94.8} & 71.6 \\
    \textbf{Fish Audio \rtmini{}} & 84.9 & \textbf{99.7} & \textbf{80.7} & 78.7 / 68.0 / \textbf{95.3} & 76.8 & 82.6 & 68.7$^{\dagger}$ \\
    GPT-Live-1 (Astra, medium) & 83.6 & 90.1 & 80.4 & \textbf{84.0} / 71.3 / 86.0 & 74.2 & 89.6 & 74.5 \\
    Eleven Realtime v1 Max & 80.2 & 98.8 & 57.8 & 63.3 / 39.3 / 70.7 & 75.3 & 89.1 & 47.6 \\
    Qwen Audio 3.0 Realtime Plus & 75.5 & 99.2 & 59.8 & 64.7 / 55.3 / 59.3 & 56.3 & 86.6 & 54.6 \\
    GPT-Realtime-2.1 High & 73.4 & 95.8 & 35.8 & 60.0 / 31.3 / 16.0 & 70.8 & 91.3 & 45.7 \\
    \bottomrule
  \end{tabular}%
  }
\end{table}

Our agent's index of 84.9 ranks fifth among the 23 systems with an index and third in Table~\ref{table:aa-s2s}, behind Gemini~4~Live~(High) (86.6) and Grok~Voice~3.0 (85.5).
It ties for second of 46 systems on Big~Bench~Audio and for third of 25 on $\tau$-Voice~2.0 (363 of 450 calls passed), where its telecom score of 95.3 is 9.3 points above the next system in the table.
Its Arena score of 76.8 (Elo 1008, 95\% CI 983--1034; 10th of 32 systems) is third in the table.
Its weakest score is the task success rate, 82.6 (265 of 321 calls; Wilson 95\% CI 78.0--86.3; 20th of 32), below every system in the table and the main reason it trails Gemini~4~Live~(High) and Grok~Voice~3.0.
On Artificial~Analysis's Time to First Audio leaderboard (mean over the Big~Bench~Audio run), our production endpoint measures 1.448\,s (29th of 41 systems).

\paragraph{$\tau$-Voice~1.0.}
Artificial~Analysis no longer runs $\tau$-Voice~1.0, so we ran its protocol (278 tasks) three times against our production endpoint and scored 67.5, 67.6, and 71.0, a mean of 68.7 (airline 61.3, retail 60.8, telecom 83.9; approximate 95\% CI 65.3--72.1).
The serving system received minor updates between runs, including two changes of the agent's voice; the model and its sampling settings stayed the same.

\subsection{Audio Understanding}\label{sec:eval-audio}

Unlike the live end-to-end voice-agent evaluations in Section~\ref{sec:eval-live}, the benchmarks in this subsection evaluate the standalone speech-in, text-out Thinker model (\rtmini{} directly, offline without the full-duplex ATD and TTS pipeline).
Table~\ref{table:audio-understanding} reports MMAU test-mini~\citep{sakshi2024mmau}, MMSU~\citep{wang2025mmsu}, and MMAR~\citep{ma2025mmar}, each run three times with thinking enabled.
Among open models of similar or smaller size, \rtmini{} leads on MMSU and MMAR and is on par on MMAU.
Larger models, such as Qwen3.5-Omni-Plus, StepAudio~3~Realtime (196B total, 11B active parameters), and Gemini~3.1~Pro, remain ahead on MMAU and MMAR.
MMAU and MMAR are graded by an LLM judge; exact matching on the same outputs gives nearly the same accuracy (MMAU 77.2, 76.6, and 76.9 for the three runs), so our numbers are comparable with rule-graded reports.

\begin{table}[htbp]
  \centering
  \caption{\textbf{Audio understanding.} Our MMAU, MMSU, and MMAR scores evaluate the standalone Thinker model (\rtmini{}, offline text-output, not the full-duplex voice agent) and are reported as three-run means with 95\% bootstrap intervals; our Big~Bench~Audio (BBA) score is Artificial~Analysis's speech-output score for the full-duplex production endpoint. Other models' numbers come from their own technical reports unless marked $^{*}$ (third-party evaluation; source in the last column). $^{\text{s}}$Speech output, measured by Artificial~Analysis; unmarked BBA scores are text output. $^{\ddagger}$Far above every other model. --: not reported. \textbf{Bold}: best per column.}
  \label{table:audio-understanding}
  \small
  \setlength{\tabcolsep}{5pt}
  \renewcommand{\arraystretch}{1.1}
  \resizebox{\textwidth}{!}{%
  \begin{tabular}{@{}lccccc@{}}
    \toprule
    \textbf{Model} & \textbf{MMAU test-mini} $\uparrow$ & \textbf{MMSU} $\uparrow$ & \textbf{MMAR} $\uparrow$ & \textbf{BBA} $\uparrow$ & \textbf{Source} \\
    \midrule
    \textbf{Fish Audio \rtmini{}} & 76.9 {\scriptsize [74.5, 79.2]} & 84.3 {\scriptsize [83.3, 85.2]} & 72.0 {\scriptsize [69.5, 74.5]} & \textbf{99.7}$^{\text{s}}$ & Ours / AA \\
    \midrule
    \multicolumn{6}{@{}l}{\textit{Open models of similar or smaller size}} \\
    Qwen3-Omni-30B-A3B-Instruct & 77.5 & 69.0 & -- & 58.7$^{\text{s}}$ & \citet{xu2025qwen3omni} / AA \\
    Qwen3-Omni-30B-A3B-Thinking & 75.4 & 70.2 & 66.4$^{*}$ & -- & \citet{xu2025qwen3omni} / MMAR board \\
    Step-Audio-R1 & 77.7 & 75.9 & -- & 98.7 & \citet{tian2025stepaudior1} \\
    MiMo-Audio-7B-Instruct & 74.9 & 61.7 & 63.6 & 72.9 & \citet{xiaomi2025mimoaudio} \\
    Kimi-Audio~\citep{kimi2025kimiaudio} & 69.6$^{*}$ & 59.8$^{*}$ & 48.0$^{*}$ & 59.4$^{*}$ & \citet{wu2025stepaudio2,xiaomi2025mimoaudio} \\
    \midrule
    \multicolumn{6}{@{}l}{\textit{Larger or proprietary models}} \\
    Qwen3.5-Omni-Plus & \textbf{82.2} & 82.8 & 80.0 & 98.7$^{\text{s}}$ & \citet{qwen2026qwen35omni} / AA \\
    StepAudio 3 Realtime & 79.0 & \textbf{90.6}$^{\ddagger}$ & \textbf{86.5} & 98.1 / \textbf{99.7}$^{\text{s}}$ & \citet{lin2026stepaudio3} / AA \\
    Gemini 3.1 Pro & 81.1$^{*}$ & 81.3$^{*}$ & 83.7$^{*}$ & -- & \citet{qwen2026qwen35omni} \\
    GPT-4o Audio & 62.5$^{*}$ & 56.4$^{*}$ & 63.5$^{*}$ & 70.2$^{*}$ & \citet{xu2025qwen3omni,xiaomi2025mimoaudio} \\
    \bottomrule
  \end{tabular}%
  }
\end{table}

\paragraph{Audio~MultiChallenge.}
Audio~MultiChallenge~\citep{gosai2025audiomc} contains 452 real multi-turn spoken dialogues and is released openly with its rubrics.
Earlier user turns are given as audio, earlier assistant turns as text, and the final reply is graded against 1,712 atomic rubric items; a dialogue passes only if all of its items do.
As with MMAU, MMSU, and MMAR, we evaluate the standalone Thinker model (\rtmini{}, text-output) rather than the full-duplex voice agent.
\rtmini{} has not been evaluated by the leaderboard's maintainers: we ran the benchmark ourselves on the released data with the official rubric prompts.
The leaderboard judges with o4-mini, which our API provider no longer serves, so we judged our six runs with GPT-5~Mini, whose agreement with human raters in the benchmark paper is nearly the same ($\kappa$ 0.870 against 0.873).
In this evaluation \rtmini{} passes 63.6\% of dialogues (95\% CI 60.0--67.3; 59.4 under our internal DeepSeek~V4.1~Flash judge).
Against the official text-output leaderboard (Table~\ref{table:audiomc}), only Gemini~4 models score higher, and our interval overlaps the next two entries.

\begin{table}[htbp]
  \centering
  \caption{\textbf{Audio~MultiChallenge, text-output models.} APR: share of the 452 dialogues in which every rubric item passes. ARS: mean share of rubric items passed. Other models were evaluated by the benchmark's maintainers with an o4-mini judge, on the official leaderboard (accessed December 2026) or in~\citet{gosai2025audiomc}. Ours evaluates the standalone Thinker model (\rtmini{}, text-output, not the full-duplex voice agent) on the open-source release, not a leaderboard entry: the mean of six runs judged with GPT-5~Mini using the official rubric prompts (59.4 APR and 76.3 ARS under our internal judge). --: not reported. \textbf{Bold}: best per column.}
  \label{table:audiomc}
  \small
  \setlength{\tabcolsep}{6pt}
  \renewcommand{\arraystretch}{1.1}
  \begin{tabular}{@{}lccl@{}}
    \toprule
    \textbf{Model} & \textbf{APR} $\uparrow$ & \textbf{ARS} $\uparrow$ & \textbf{Source} \\
    \midrule
    Gemini 4 Neon (high) & \textbf{72.57} & -- & Leaderboard \\
    \textbf{Fish Audio \rtmini{} (Thinker)} & 63.6 {\scriptsize [60.0, 67.3]} & 79.8 & Ours, self-evaluated \\
    Gemini 3.8 Flash (high) & 60.40 & -- & Leaderboard \\
    SOV-Omni-1-Mini & 59.69 & -- & Leaderboard \\
    Gemini 3 Pro Preview (thinking high) & 54.65 & \textbf{82.54} & \citet{gosai2025audiomc} \\
    Gemini 2.5 Pro & 46.90 & 78.91 & \citet{gosai2025audiomc} \\
    gpt-realtime-1.5 & 29.87 & -- & Leaderboard \\
    GPT-4o Audio Preview & 25.44 & 67.58 & \citet{gosai2025audiomc} \\
    \bottomrule
  \end{tabular}
\end{table}

\FloatBarrier
\section{Conclusion}\label{sec:conclusion}

We presented and open-sourced Fish~Audio~\rtmini{}, a 35B-A3B speech-in, text-out reasoning model that serves as the brain of Fish~Audio's full-duplex voice agent.
Its audio encoder was made causal, so speech never has to be encoded twice, and was frozen after alignment; its training ends with reinforcement learning on simulated phone calls with noisy, interrupting callers.
The resulting full-duplex agent scores 84.9 on the Artificial~Analysis Speech-to-Speech index, with the best Big~Bench~Audio and $\tau$-Voice~2.0 scores among the major-lab systems we compare against, while the standalone Thinker model leads open audio language models of its size on MMSU and MMAR.
Its main weakness is completing tool calls in open-ended live conversations: its Arena task success rate is the lowest in our comparison.

\section{Authors}

\textbf{Core Contributors}

The core contributors are listed in alphabetical order by last name:

Yifan Cheng, Shijia Liao, Jiahua Liu, Qingzheng Wang, Chang Zeng, Haoyang Zhang, Xiangyu Zhang

\textbf{Contributors}

The contributors are listed in alphabetical order by last name:

Xin Chen, Zeyuan Cui, Tianyi Guan, Shidong Li, Tianyu Li, Songting Liu, Yun Liu, Gangin Park, Jiawei Qian, Xuan Shi, Xuehao Yang

For correspondence, please contact oss@fish.audio.

\bibliography{realtime1/realtime1}
\bibliographystyle{colm2024_conference}

\clearpage
\appendix

\section{Evaluation Protocols}\label{app:protocols}

This appendix gives the settings behind Section~\ref{sec:evaluation}.

\subsection{Audio Understanding and Audio MultiChallenge}\label{app:proto-audio}

\begin{table}[htbp]
  \centering
  \caption{\textbf{Protocol for audio understanding and Audio~MultiChallenge (standalone Thinker model, offline text-output).}}
  \label{table:proto-audio}
  \small
  \setlength{\tabcolsep}{6pt}
  \renewcommand{\arraystretch}{1.12}
  \begin{tabularx}{\textwidth}{@{} >{\raggedright\arraybackslash}p{3.1cm} >{\raggedright\arraybackslash}X @{}}
    \toprule
    \textbf{Setting} & \textbf{Configuration} \\
    \midrule
    Evaluated model & Standalone \rtmini{} Thinker (causal audio encoder + \rtthinker{}, offline speech-in, text-out; excludes the full-duplex ATD and TTS pipeline) \\
    Inference & Our SGLang-based engine; thinking enabled; 32,768 tokens shared by thinking and reply; a reply whose thinking never closes counts as wrong \\
    Sampling & Temperature 1.0, top-$p$ 0.9, top-$k$ 30 \\
    Test sets & MMAU test-mini 1,000; MMSU 5,000, after re-encoding mispackaged MP3-in-WAV and FLAC-in-WAV files in the release archive to standard PCM; MMAR 1,000; Audio~MultiChallenge 452 dialogues with 1,712 rubric items \\
    Runs & Three for MMAU, MMSU, and MMAR; six for Audio~MultiChallenge \\
    Grading & MMAU and MMAR: LLM judge, cross-checked with exact matching. MMSU: exact match of the option letter. Audio~MultiChallenge: each rubric item judged separately; a dialogue passes only if all of its items pass (APR); ARS is the mean share of items passed \\
    Judges & Internal: DeepSeek~V4.1~Flash via OpenRouter, reasoning off, temperature 0. Audio~MultiChallenge re-judging: GPT-5~Mini via OpenRouter on the OpenAI provider, replaying the saved official rubric prompts of all six runs (10,272 calls, none failed) \\
    Audio~MultiChallenge setup & Run by us on the open-source release with the official rubric prompts; the model was not evaluated by the leaderboard's maintainers. Earlier user turns are replayed as audio with their transcripts withheld; earlier assistant turns are the dataset's text; only the final reply is graded \\
    \bottomrule
  \end{tabularx}
\end{table}

\subsection{Live Voice-Agent Benchmarks}\label{app:proto-live}

\paragraph{Artificial~Analysis Speech-to-Speech v2.1.}
Following the published methodology~\citep{artificialanalysis2026s2s}:
Big~Bench~Audio has 1,000 spoken logical-reasoning questions, 250 in each of four categories, answered in speech, transcribed, judged by an LLM, and averaged over three runs.
$\tau$-Voice~2.0 has 50 calls in each of airline, retail, and telecom per run, with a GPT-5.5 caller voiced by ElevenLabs and a 2,400\,s limit per call; pass@1 is averaged over domains and then over three runs (450 calls).
In our final report from Artificial~Analysis, no scored call had an infrastructure failure; 7 calls that lost the WebSocket connection were rerun from the start.
The Arena score maps a Bradley--Terry Elo rating, fitted on blind pairwise human calls with scenario cards and anchored at GPT~Realtime~1.5 = 1000, to $100 / \bigl(1 + 10^{(800 - \text{Elo})/400}\bigr)$.
The task success rate uses an LLM judge to check whether the final tool calls of tool-bearing Arena calls complete the task.
The index is the plain mean of the four scores, and a system needs all four to be indexed.

\paragraph{$\tau$-Voice~1.0, run by us.}
Following Artificial~Analysis's retired setup, we run all 278 tasks of $\tau^2$-bench~\citep{barres2025tau2} (50 airline, 114 retail, 114 telecom; 600\,s limit per call) three times against our production endpoint, 12 calls at a time, with the model at temperature 0.6.
The caller is \texttt{gpt-4.1} at temperature 0, which also decides interruptions and backchannels; its speech uses ElevenLabs \texttt{eleven\_v3} with five persona voices following $\tau^2$-bench, and it hears the agent through Deepgram Nova-3.
Natural-language assertions are graded by \texttt{gpt-4.1}; when the caller is suspected of inventing facts, \texttt{claude-opus-4.5} audits the call and up to 3 retries are allowed.

\subsection{Confidence Intervals}\label{app:proto-ci}

For MMAU, MMSU, MMAR, and Audio~MultiChallenge, 95\% intervals come from 10,000 bootstrap resamples of items~\citep{efron1979bootstrap}, after averaging each item over runs.
For the Arena task success rate (265 of 321 calls) we report the Wilson interval.
For $\tau$-Voice~1.0 the interval is estimated from per-domain pass counts, treating the three runs as independent samples.

\section{Training Details}\label{app:training}

Table~\ref{table:recipe} lists the recipe of every step.

\begin{table}[htbp]
  \centering
  \caption{\textbf{Training recipe by step.} Thinker: \rtthinker{}. Supervised stages use Muon~\citep{jordan2024muon} with an update scale factor of 0.2, gradient clipping at 1.0, BF16 compute with FP32 master weights, linear warmup followed by cosine decay, and weight decay 0 (0.01 during alignment). RL stages use Adam at a constant learning rate and GRPO without a KL penalty; the dialogue and agentic stages use a group-mean baseline without standard-deviation scaling, a per-token loss, and a clip ratio of 0.2. --: not reported.}
  \label{table:recipe}
  \small
  \setlength{\tabcolsep}{4pt}
  \renewcommand{\arraystretch}{1.12}
  \begin{tabularx}{\textwidth}{@{} l r >{\raggedright\arraybackslash}p{4.1cm} >{\raggedright\arraybackslash}p{3.0cm} >{\raggedright\arraybackslash}X @{}}
    \toprule
    \textbf{Stage} & \textbf{Steps} & \textbf{Batch size} & \textbf{Learning rate} & \textbf{Trained modules} \\
    \midrule
    Alignment 1 & 6,800 & 16 packs of 8 $\times$ 16K tokens & $10^{-3}$, warmup 150 & Projector \\
    Alignment 2 & 20,400 & 16 packs of 8 $\times$ 16K tokens & $10^{-4}$, warmup 150 & Encoder, projector \\
    Mid-training & 95,594 + 1,500 & 128 $\times$ 32K tokens & $2{\times}10^{-5} \rightarrow 2{\times}10^{-6}$, warmup 1,000; then $10^{-5} \rightarrow 2{\times}10^{-6}$, warmup 100 & Thinker, projector, MTP \\
    SFT 1 & 1,801 & 64 $\times$ 32K tokens & $2{\times}10^{-5} \rightarrow 2{\times}10^{-6}$, warmup 100 & Thinker, projector, MTP \\
    SFT 2 & 791 & 64 $\times$ 32K tokens & $10^{-5} \rightarrow 2{\times}10^{-6}$, warmup 50 & Thinker, projector, MTP \\
    Audio understanding RL & -- & 32 prompts $\times$ 8 samples; replies up to 8,192 tokens & $10^{-6}$ & Thinker \\
    Dialogue RL & -- & 32 prompts $\times$ 8 samples; context 14,336, replies up to 12,288 & $10^{-6}$ & Thinker, projector \\
    Agentic RL & -- & 32 tasks $\times$ 8 calls; call context 65,536, turns up to 8,192 & $10^{-6}$ & Thinker \\
    \bottomrule
  \end{tabularx}
\end{table}

\section{Extended Results}\label{app:extended}

\subsection{Audio MultiChallenge under Two Judges}\label{app:audiomc-detail}

Across the 10,272 rubric decisions of our six runs, GPT-5~Mini and our internal DeepSeek~V4.1~Flash judge agree on 94.5\% ($\kappa = 0.793$).
GPT-5~Mini marks 85.2\% of items satisfied against 83.0\%: 402 items flip from fail to pass and 168 from pass to fail, which raises APR by 4.20 points on paired dialogues (95\% CI +2.29 to +6.19).

\begin{table}[htbp]
  \centering
  \caption{\textbf{Audio~MultiChallenge (standalone Thinker model, text-output), six runs under two judges, and APR by axis under GPT-5~Mini.}}
  \label{table:audiomc-judges}
  \small
  \setlength{\tabcolsep}{5pt}
  \renewcommand{\arraystretch}{1.12}
  \begin{tabularx}{\textwidth}{@{} >{\raggedright\arraybackslash}p{3.0cm} >{\raggedright\arraybackslash}X c c c @{}}
    \toprule
    \textbf{Judge} & \textbf{APR of each run} & \textbf{Mean (SD)} & \textbf{95\% CI} & \textbf{ARS} \\
    \midrule
    DeepSeek V4.1 Flash & 56.64, 59.51, 61.28, 58.85, 59.96, 60.18 & 59.40 (1.58) & $[55.68, 63.16]$ & 76.34 \\
    GPT-5 Mini & 61.50, 64.38, 64.16, 64.60, 63.27, 63.72 & 63.61 (1.13) & $[59.96, 67.26]$ & 79.75 \\
    \bottomrule
  \end{tabularx}
  \vspace{4pt}
  \begin{tabularx}{\textwidth}{@{} >{\centering\arraybackslash}X >{\centering\arraybackslash}X >{\centering\arraybackslash}X >{\centering\arraybackslash}X @{}}
    \toprule
    \textbf{Inference Memory (132)} & \textbf{Instruction Retention (120)} & \textbf{Self-Coherence (83)} & \textbf{Voice Editing (117)} \\
    \midrule
    66.9 & 72.5 & 61.2 & 52.4 \\
    \bottomrule
  \end{tabularx}
\end{table}

\end{document}